\documentclass[aps,prc,reprint,amsmath,amssymb,floatfix]{revtex4-2}

\usepackage{graphicx}
\usepackage{makecell}
\usepackage{booktabs}
\usepackage{array}
\usepackage{stfloats}

\begin{document}
	
	\title{Extended Quantum Diffusion Approach to Capture Reactions with Actinides}
	
	\author{V.V. Sargsyan}
	\affiliation{Joint Institute for Nuclear Research, 141980 Dubna, Russia}
	\affiliation{Alikhanyan National Laboratory, 0036 Yerevan, Armenia}

    \author{W.M. Seif}
	\affiliation{Joint Institute for Nuclear Research, 141980 Dubna, Russia}
	\affiliation{Cairo University, Faculty of Science, Department of Physics, 12613 Giza, Egypt}

    \author{N.V. Antonenko}
	\affiliation{Joint Institute for Nuclear Research, 141980 Dubna, Russia}
	\affiliation{Tomsk Polytechnic University, 634050 Tomsk, Russia}
	
	\author{G.G. Adamian}
	\affiliation{Joint Institute for Nuclear Research, 141980 Dubna, Russia}

\begin{abstract}
The Extended Quantum Diffusion Approach (EQDA), incorporating coordinate-dependent friction, is applied in a systematic study of capture cross sections for various projectile-target combinations involving the actinide nuclei ($^{238}$U, $^{244}$Pu, and $^{248}$Cm). For reactions with positive $Q_{2n}$ values, two-neutron transfer is assumed to occur before capture, resulting in an effective post-transfer entrance channel with modified nuclear properties and quadrupole deformations. The calculated excitation functions describe the available experimental data reasonably well down to deep sub-barrier energies, reaching about 15 MeV below the spherical Coulomb barrier.
The systematic analysis shows that the sub-barrier slopes of the excitation functions are governed by an interplay between nuclear deformation and the dissipative entrance-channel dynamics.
A comparison of the initial and effective post-transfer channels illustrates the influence of the adopted effective-channel prescription, including the change in the description of projectile deformation. A comparison with constant friction demonstrates the role of coordinate-dependent dissipation in the deep sub-barrier region.

\end{abstract}	
	
	\maketitle
	
\section{Introduction}
	
The synthesis of superheavy elements (SHEs, $Z>103$) in heavy-ion fusion reactions remains one of the central topics of modern nuclear physics. In these reactions, the first key stage is capture, in which the projectile is trapped by the target nucleus and a dinuclear system is formed. Capture at energies near and below the Coulomb barrier is of particular interest, because the dinuclear system is formed with lower excitation energy in this energy region. This is favorable for the survival of the compound nucleus against fission. At the same time, both the capture process itself and the further evolution of the dinuclear system toward complete fusion depend strongly on the reaction dynamics, especially in the sub-barrier region.

In many reactions, couplings between the relative motion and low-lying collective modes lead to an enhancement of the capture excitation function~\cite{Stokstad78,Reisdorf82}, whereas for other reactions experimental data show a much steeper fall-off of the cross section in the deep sub-barrier region~\cite{Montagnoli23,Jiang24,Stefanini10,Jiang06}. While the standard coupled-channel (CC) approach effectively reproduces the cross section near the Coulomb barrier, it often overestimates the capture or fusion probability at lower energies. This discrepancy, known as fusion hindrance, suggests that additional physical effects, such as the saturation of nuclear properties at small distances or the role of dissipative forces, become important. Consequently, a more comprehensive dynamical description is required to account for both the enhancement near the barrier and the steep fall-off of the excitation functions at lower energies.

The Quantum Diffusion Approach (QDA), based on the quantum master equation for the reduced density matrix, was developed in Refs.~\cite{Sargsyan09,Sargsyan10,Sargsyan11} to study capture reactions. In this formalism, the reaction is treated in terms of a single collective variable: the relative distance $R$ between the colliding nuclei. While the CC method explicitly couples a limited number of specific states, the QDA considers the coupling of the relative motion to a wide range of internal degrees of freedom—including non-collective single-particle excitations and low-lying collective modes—as the source of fluctuation and dissipation. By treating these interactions statistically, the formalism naturally incorporates many quantum-mechanical and non-Markovian effects that accompany the passage through the potential barrier. Furthermore, the effects of nuclear deformation, which play a critical role in heavy-ion collisions, are included through the dependence of the nucleus-nucleus potential on the mutual orientations of the colliding nuclei~\cite{Sargsyan1112,Sargsyan16}. This approach has been successfully applied to systematically describe capture/fusion cross sections across a wide range of experimental data involving both medium-mass and heavy nuclei at energies near and below the Coulomb barrier (up to 3–5 MeV below the barrier). However, despite these successes, applying the QDA to capture reactions at lower energies required additional improvements. In the standard QDA, the coupling between the collective relative motion and the internal degrees of freedom is treated as a constant, which results in a fixed nuclear friction. However, for collisions occurring significantly below the Coulomb barrier, the external turning point is located at larger internuclear distances. In this region, the overlap of the nuclear densities is much weaker, which physically implies that the nuclear friction should also be reduced.

In Refs.~\cite{Sargsyan20,Sargsyan22}, the Extended Quantum Diffusion Approach (EQDA), which incorporates the coordinate dependence of the friction coefficient and, consequently, its energy dependence, was introduced. In the present work, we apply this extension systematically to capture reactions involving the actinide nuclei $^{238}$U, $^{244}$Pu, and $^{248}$Cm. Particular attention is paid to the deep sub-barrier region, where the external turning point moves to larger internuclear distances and the reduction of nuclear friction becomes increasingly relevant. In addition, for reactions with positive $Q_{2n}$, the previously developed effective-channel treatment of two-neutron transfer is included. This allows us to examine separately the influence of the post-transfer entrance-channel properties and that of the coordinate-dependent dissipative dynamics on the calculated excitation functions. Such calculations are particularly relevant for ongoing and future experiments at the Superheavy Element Factory (SHE Factory) in Dubna.

\section{Formalism of EQDA}

As mentioned previously, in the EQDA, the interaction between the two nuclei is treated in terms of the relative distance $R$ between their centers of mass. For an inverted oscillator potential and linear coupling between the collective coordinate $R$ and the internal excitations, the capture probability is obtained by integrating the propagator:
\begin{equation}
	G=\pi^{-1}|\text{det}~\Sigma^{-1}|^{1/2}\exp(-q^{T}\Sigma^{-1}q)
\end{equation}
from the initial state $(R_0, P_0)$ at time $t=0$ to the final state $(R, P)$ at time $t$~\cite{Dodonov86}. Here, $R$ is defined with respect to the position $R_b$ of the Coulomb barrier, and $P$ is the conjugate momentum. The variables are defined as $q = [q_R, q_P]$, $q_R(t) = R-\overline{R(t)}$, and $q_P(t) = P-\overline{P(t)}$, with the initial conditions $\overline{R(t=0)}=R_{0}$ and $\overline{P(t=0)}=P_{0}$. The variances are given by $\Sigma_{kk'}(t)=\overline{2q_{k}(t)q_{k'}(t)}$, where $\Sigma_{kk'}(t=0)=0$ for $k, k'=R, P$.
For the capture probability, one obtains:
\begin{equation}
	\begin{split}
		P_{\text{cap}} & = \lim_{t\rightarrow\infty}\int_{-\infty}^{R_{in}}dR\int_{-\infty}^{\infty}dP G(R,P,t|R_{0},P_{0},0) \\
		& = \lim_{t\rightarrow\infty}\frac{1}{2}\text{erfc}\left[\frac{-R_{in}+\overline{R(t)}}{\sqrt{\Sigma_{RR}(t)}}\right].
	\end{split}
	\label{PErfc}
\end{equation}
As $t\rightarrow\infty$, the internal turning point satisfies $R_{in}\ll \overline{R(t)}$. Therefore, the capture probability is determined by the ratio of the mean value of the collective coordinate, $\overline{R(t)}$, to its variance, $\Sigma_{RR}(t)$.
In Refs.~\cite{Sargsyan10,Sargsyan1112,Adamian05,Kanokov05}, using the total Hamiltonian of the system—which includes the collective subsystem, the environment (mimicking the internal excitations), and the coupling between them—the following explicit expressions for the collective coordinate and its variance were obtained:
\begin{equation}
	\overline{R(t)}=A_{t}R_{0}+B_{t}P_{0},
\end{equation}
\begin{equation}
	\begin{split}
		\Sigma_{RR}(t) & = \frac{4\hbar^{2}\lambda\epsilon\mu\gamma^{2}}{\pi}\int_{0}^{t}d\tau'\beta_{\tau'}\int_{0}^{t}d\tau''\beta_{\tau''} \\
		& \times \int_{0}^{\infty}d\Omega\frac{\Omega}{\Omega^{2}+\gamma^{2}}\coth\left[\frac{\hbar\Omega}{2T}\right]\cos\left[\Omega(\tau'-\tau'')\right].
	\end{split}
	\label{sigmi}
\end{equation}
Here, $\mu=m_0 A_1 A_2/(A_1+A_2)$ is the reduced mass of the system ($m_0$ is the nucleon mass) and
\begin{eqnarray}\nonumber
	B_{t}&=&\frac{1}{\mu}\sum_{i=1}^{3}\beta_{i}(s_{i}+\gamma)e^{s_{i}t},\\  A_{t}&=&\sum_{i=1}^{3}\beta_{i}[s_{i}(s_{i}+\gamma)+2\hbar\lambda\epsilon\gamma]e^{s_{i}t}.
	\label{AtBt}
\end{eqnarray}
with the initial conditions $\Sigma_{RR}(0)=0$, $A_{0}=1$, and $B_{0}=0$. In Eq.~(\ref{AtBt}), the coefficients are given by $\beta_{1}=[(s_{1}-s_{2})(s_{1}-s_{3})]^{-1}$, $\beta_{2}=[(s_{2}-s_{1})(s_{2}-s_{3})]^{-1}$, and $\beta_{3}=[(s_{3}-s_{1})(s_{3}-s_{2})]^{-1}$, where $s_{i}$ denote the real roots ($s_{1}\ge0>s_{2}\ge s_{3}$) of the following equation:
\begin{equation}
	(s+\gamma)(s^{2}-\epsilon^{2})+2\hbar\lambda\epsilon\gamma s=0.
	\label{korni}
\end{equation}
The roots of Eq.~(\ref{korni}), and consequently the dynamics of the system, are fully determined by the asymptotic values of the system's physical characteristics $\gamma$, $\omega$, and $\lambda$ through the expressions:
\begin{equation}
	\lambda=-(s_{1}+s_{2})
\end{equation}
and
\begin{equation}
	\omega=\epsilon\left(\frac{(s_{1}+\gamma)(s_{2}+\gamma)}{(s_{1}+\gamma)(s_{2}+\gamma)-2\hbar\lambda\gamma\epsilon}\right)^{1/2}.
\end{equation}
The quantity $\gamma^{-1}$ is the memory time for dissipation of the relative-motion energy by the internal subsystem, or, equivalently, the inverse bandwidth of the internal subsystem excitations. The parameter $\lambda$ is the nuclear friction, which determines the average coupling strength between the collective subsystem and internal excitations, and $\omega$ is the frequency of the inverted oscillator.

The real interaction potential between the colliding nuclei, particularly at low energies, can deviate significantly from the parabolic shape of an inverted oscillator. However, this potential can be locally approximated at each collision energy $E_{\text{c.m.}}$ by an effective inverted oscillator. To ensure a consistent description of the barrier penetration dynamics, this effective oscillator is chosen to match the height ($V_b$) and position ($R_b$) of the real barrier at a given $E_{\text{c.m.}}$. Following the method proposed in Refs.~\cite{Sargsyan20,Sargsyan22}, the energy-dependent frequency is defined as
\begin{equation}
	\omega(E_{\text{c.m.}}) = \sqrt{\frac{2(V_{B} - E_{\text{c.m.}})}{\mu(R_{\text{ext}} - R_{B})^2}}.
\end{equation}
Here, $R_{\text{ext}}$ denotes the external turning point. In the limit in which $E_{\text{c.m.}}$ and $R_{\text{ext}}$ approach $V_{B}$ and $R_{B}$, respectively, the frequency $\omega(E_{\text{c.m.}})$ reduces to the standard curvature of the Coulomb barrier:
\begin{equation}
	\omega_{B} = \omega(R_{B}) = \sqrt{-\frac{1}{\mu} \left. \frac{d^{2}V}{dR^{2}} \right|_{R=R_{B}}}.
\end{equation}

Because energy dissipation in heavy-ion collisions is governed by the nuclear interaction, the friction coefficient should naturally depend on the nuclear part of the potential, which determines the interaction strength. To incorporate this dependence into the EQDA, we follow the approach proposed in Refs.~\cite{Gross78,Weidemul80} for deep inelastic collisions, in which the friction is proportional to the square of the nuclear force:
\begin{equation}
	\lambda(E_{\text{c.m.}}) = \lambda_b \left[ \left. \frac{\nabla V_N(R)}{\nabla V_N(R_b)} \right|_{R=R_{\text{ext}}} \right]^2.
	\label{lambda}
\end{equation}
This functional form of $\lambda(R)$ accounts for the overlap of the nuclear surfaces and ensures that the friction diminishes as the distance between the nuclei increases beyond the barrier position. Evaluating this expression at the external turning point $R_{\text{ext}}(E_{\text{c.m.}})$ yields the energy-dependent friction $\lambda(E_{\text{c.m.}})$ used in our cross-section calculations.

The dependence of the friction coefficient on the bombarding energy naturally implies an energy dependence of the internal excitation width $\gamma$. Since $\lambda$ and $\gamma$ both characterize the coupling between the collective motion and the internal excitations, they are physically interrelated. To account for this, the energy-dependent parameter $\gamma(E_{\text{c.m.}})$ is expressed as
\begin{equation}
	\gamma(E_{\text{c.m.}}) = \gamma_b \exp \left[ \kappa \frac{\omega(E_{\text{c.m.}})}{\lambda(E_{\text{c.m.}})} \right].
	\label{gamma}
\end{equation}
where the coefficient $\kappa$ is defined as
\begin{equation}
	\kappa = \sqrt{\frac{2V_b}{\mu\omega_b^2(R_1 + R_2)^2 - 2V_b}}.
	\label{kappa}
\end{equation}
It should be emphasized that $\kappa$ is not an adjustable parameter; all values used below are calculated directly from Eq.~(\ref{kappa}).
The value of $\kappa$ depends on the nuclear radii $R_{1,2}$, the reduced mass $\mu$, the barrier frequency $\omega_b$, and the barrier height $V_b$; all are calculated for spherical nuclei at zero angular momentum. Although this expression for the scaling factor $\kappa$ is phenomenological, it has been shown in Refs.~\cite{Sargsyan22,Sargsyan24} that this universal form---determined solely by the characteristics of the interaction potential---describes capture reactions for light and medium-mass nuclei, even at deep sub-barrier energies.
Such a functional form ensures the correct transition to the well-known limit: if the coupling to internal degrees of freedom is disregarded ($\lambda \rightarrow 0$) and the condition
\begin{equation}
	\frac{\lambda}{\omega} \ln(\gamma) \rightarrow \text{const}
\end{equation}
is satisfied, the capture probability $P_{\text{cap}}$ reduces to the standard quantum-mechanical barrier transmission probability:
\begin{equation}
	P_{\text{cap}} \sim \exp \left[ -2\pi(V_b - E_{\text{c.m.}}) / \hbar\omega \right].
\end{equation}
In our previous studies~\cite{Sargsyan10,Sargsyan11,Sargsyan1112,Sargsyan16}, in which a constant friction coefficient was used to calculate capture cross sections, the experimental data at energies near and slightly below the Coulomb barrier were well described using $\hbar\lambda = 2$~MeV and $\hbar\gamma = 32$~MeV. In the present EQDA calculations, the parameters are normalized to reproduce the same physical values at the barrier ($E_{\text{c.m.}}=V_b$): $\hbar\lambda(V_b)=2$~MeV and $\hbar\gamma(V_b)=32$~MeV. Notably, the results are not very sensitive to these parameters; for example, changing $\lambda_b$ by a factor of two alters the calculated cross sections by less than 2\%.

Combining Eqs.~(\ref{PErfc}), (\ref{sigmi}), (\ref{AtBt}), and (\ref{korni}), we arrive at the final analytical expression for the capture probability:
\begin{equation}
	P_{\text{cap}} = \frac{1}{2} \text{erfc} \left[ \left( \frac{\pi s_1 (\gamma - s_1)}{2\hbar\mu (\epsilon^2 - s_1^2)} \right)^{1/2} \frac{\mu\epsilon^2 R_0/s_1 + P_0}{[\gamma \ln(\gamma/s_1)]^{1/2}} \right].
\end{equation}
For sub-barrier energies ($E_{\text{c.m.}} < V_b$), we neglect the dissipation of kinetic energy before the nuclei reach the external turning point $R_{\text{ext}}$. Consequently, the initial position and momentum are set to $R_0 = R_{\text{ext}}$ and $P_0 = 0$, respectively. In this regime, the parameters $\lambda$, $\omega$, and $\gamma$ are evaluated at $R = R_{\text{ext}}$ and thus exhibit a smooth dependence on $E_{\text{c.m.}}$.

For energies at or above the barrier ($E_{\text{c.m.}} \ge V_b$), the initial position is fixed at the barrier radius, $R_0 = R_b$. To account for the energy dissipation during the approach to the barrier, the initial momentum is taken to be
$P_0=-\sqrt{2\mu(E_{\text{c.m.}}-V_b)}\exp(-\lambda_b t_{\text{int}}).$
The interaction time $t_{\text{int}}$ is estimated as the traversal time through a short-range dissipative region of the order of 1 fm, $
t_{\text{int}}\simeq \frac{\Delta R}{v},
v\simeq c\sqrt{\frac{2(E_{\text{c.m.}}-V_b)}{\mu c^2}},
$
which gives $t_{\text{int}}\propto(E_{\text{c.m.}}-V_b)^{-1/2}$. When times are expressed in fm/$c$ and energies in MeV, the dimensionless damping exponent is given by $\lambda_b t_{\text{int}}=(\hbar\lambda_b)(c t_{\text{int}})/(\hbar c)$.
In this over-barrier case, the dynamical parameters are fixed at their physical values at the barrier position: $\hbar\lambda(V_b) = 2$~MeV, $\hbar\gamma(V_b) = 32$~MeV, while $\omega_b$ corresponds to the standard barrier curvature.

\section{Nucleus–nucleus potential}

The total interaction potential between the two colliding nuclei consists of the Coulomb ($V_C$), nuclear ($V_N$), and centrifugal ($V_{\ell}$) components:
\begin{equation}
	V(R, \theta_1, \theta_2, \ell) = V_C(R, \theta_1, \theta_2) + V_N(R) + \frac{\hbar^2 \ell(\ell + 1)}{2\mu R^2},
\end{equation}
where $\theta_1$ and $\theta_2$ are the angles between the symmetry axes of the deformed nuclei and the beam direction. In the present approach, the orientation dependence of the short-range nuclear potential $V_N(R)$ is neglected, since its contribution is expected to be small relative to the multipole effects in the long-range Coulomb part.

For quadrupole-deformed nuclei, the Coulomb interaction is given by:
\begin{equation}
	\begin{split}
		V_C(R, \theta_1, \theta_2) &= \frac{Z_1 Z_2 e^2}{R} + \left( \frac{9}{20\pi} \right)^{1/2} \frac{Z_1 Z_2 e^2}{R^3} \sum_{i=1,2} R_i^2 \beta_2^{(i)} \\
		&\times \left[ 1 + \frac{2}{7} \left( \frac{5}{\pi} \right)^{1/2} \beta_2^{(i)} \right] P_2(\cos \theta_i),
	\end{split}
	\label{CoulPot}
\end{equation}
where $P_2(\cos \theta_i)$ is the second-order Legendre polynomial and $R_{i}$ are the radii of the corresponding spherical nuclei. Note that the term proportional to $\beta_2^{(1)} \beta_2^{(2)}$ has a shorter range~\cite{Denisov07} and is therefore neglected in Eq.~(\ref{CoulPot}). Consequently, the nuclear deformation effects are primarily incorporated through the dependence of the Coulomb barrier on the quadrupole deformation parameters $\beta_2^{(i)}$ and the mutual orientation angles $\theta_i$ of the interacting nuclei.

For the nuclear part of the potential, $V_N(R)$, the double-folding formalism is used:
\begin{equation}
	V_N(R) = \int d\mathbf{r}_1 d\mathbf{r}_2 \rho_1(\mathbf{r}_1) \rho_2(\mathbf{R} - \mathbf{r}_2) F(\mathbf{r}_1 - \mathbf{r}_2),
\end{equation}
where $F(\mathbf{r}_1 - \mathbf{r}_2)$ denotes the density-dependent effective nucleon-nucleon (NN) interaction. We employ the isoscalar NN force in the Migdal form~\cite{Migdal67}:
\begin{equation}
	F(\mathbf{r}_1 - \mathbf{r}_2) = C_0 \left[ F_{\text{in}} \frac{\rho(\mathbf{r}_1)}{\rho_{00}} + F_{\text{ex}} \left( 1 - \frac{\rho(\mathbf{r}_1)}{\rho_{00}} \right) \right] \delta(\mathbf{r}_1 - \mathbf{r}_2),
\end{equation}
where $\rho(\mathbf{r}) = \rho_1(\mathbf{r}) + \rho_2(\mathbf{R} - \mathbf{r})$ is the total nuclear density of the dinuclear system, $\rho_{00} = 0.16$ fm$^{-3}$ is the saturation density, and $C_0 = 300$ MeV$\cdot$fm$^3$.
For the internal and external components of the NN interaction, we use fixed parameters $F_{\text{in}}=-0.1$ and $F_{\text{ex}}=-12.85$.
The nucleon densities $\rho_i(\mathbf{r}_i)$ are taken in the two-parameter symmetrized Woods-Saxon form, with nuclear radius parameters $r_{0i}$ and diffuseness parameters $a_i$.

By integrating the partial capture probabilities over all possible orientations and summing over angular momenta $l$, we obtain the total capture cross section:
\begin{equation}
	\begin{split}
		\sigma_{\text{cap}}(E_{\text{c.m.}}) & = \sum_{l} \sigma_{\text{cap}}(E_{\text{c.m.}}, l) \\
		& = \pi \lambdabar^2 \sum_{l} (2l+1) \int_{0}^{\pi/2} d\theta_1 \sin(\theta_1) \\
		& \times  \int_{0}^{\pi/2} d\theta_2 \sin(\theta_2) P_{\text{cap}}(E_{\text{c.m.}}, l, \theta_1, \theta_2).
	\end{split}
\end{equation}
where $\lambdabar^2 = \hbar^2 / (2\mu E_{\text{c.m.}})$ denotes the reduced de Broglie wavelength. This expression accounts for the strong dependence of the capture probability $P_{\text{cap}}$ on the mutual orientation of the deformed nuclei at sub-barrier energies.

\section{Results and Discussion}

In this section, we present and discuss the calculated capture cross sections for various systems. The nuclear density parameters, $r_{0i}$ and $a_i$, are determined to provide an accurate description of the experimental data at energies well above the Coulomb barrier. Importantly, once these parameters are fixed for a specific nucleus, they remain strictly constant across all reactions involving that nucleus. This consistency ensures that our calculations do not rely on arbitrary local fitting; instead, the parameters for different reaction pairs are ``linked'' through the properties of the individual nuclei, thereby enhancing the predictive reliability of the model.

\setlength{\tabcolsep}{6pt}
\setlength{\extrarowheight}{4pt}

\begin{table*}[t!]
	\caption{Parameters of the entrance channels for the initial and effective systems.
		$Q_{2n}$ is the two-neutron transfer energy, $r_{0i}$ and $a_i$ are the nuclear density parameters, and $\beta_2^{(i)}$ are the quadrupole deformation parameters.
		$R_b$, $\hbar\omega_b$, and $V_b$ are the calculated radius, curvature, and height of the Coulomb barrier for spherical nuclei, respectively, and $\kappa$ is the scaling factor.
		For $R_b$, $\hbar\omega_b$, $V_b$, and $\kappa$, values in parentheses correspond to the initial systems, whereas those outside parentheses correspond to the effective post-transfer systems.
		The same $r_{0i}$ and $a_i$ values are used for both channels of each reaction.}
	\label{tab1}
	\centering
	
	\begingroup
	\setlength{\tabcolsep}{2.5pt}
	\renewcommand{\arraystretch}{1.1}
	\small
	
	\resizebox{\textwidth}{!}{
		\begin{tabular}{@{}llccccccccccc@{}}
			\hline
			\hline
			\noalign{\smallskip}
			
			Initial System & Effective System & $Q_{2n}$
			& \multicolumn{3}{c}{Projectile}
			& \multicolumn{3}{c}{Target}
			& $R_b$ & $\hbar\omega_b$ & $V_b$ & $\kappa$ \\
			
			\cline{4-6} \cline{7-9}
			\noalign{\smallskip}
			
			& (after transfer) & (MeV)
			& $r_{01}$ & $a_1$ & $\beta_2^{(1)}$
			& $r_{02}$ & $a_2$ & $\beta_2^{(2)}$
			& (fm) & (MeV) & (MeV) & \\
			
			\noalign{\smallskip}
			\hline
			\noalign{\smallskip}
			
			$^{30}$Si + $^{238}$U & $^{32}$Si + $^{236}$U
			& 4.5 & 1.1 & 0.52 & 0.217
			& 1.1 & 0.56 & 0.2821
			& 12.53 (12.45) & 3.68 (3.78) & 137.5 (138.2) & 0.63 (0.64) \\
			
			\noalign{\smallskip}
			$^{36}$S + $^{238}$U & $^{38}$S + $^{236}$U
			& 1.1 & 1.06 & 0.55 & 0.246
			& 1.1 & 0.56 & 0.2821
			& 12.58 (12.52) & 3.50 (3.58) & 156.1 (156.7) & 0.66 (0.66) \\
			
			\noalign{\smallskip}
			$^{40}$Ca + $^{238}$U & $^{42}$Ca + $^{236}$U
			& 8.6 & 1.06 & 0.55 & 0.247
			& 1.1 & 0.56 & 0.2821
			& 12.42 (12.36) & 3.49 (3.55) & 196.4 (197.1) & 0.72 (0.73) \\
			
			\noalign{\smallskip}
			$^{40}$Ar + $^{238}$U & $^{42}$Ar + $^{236}$U
			& 4.2 & 1.04 & 0.55 & 0.275
			& 1.1 & 0.56 & 0.2821
			& 12.48 (12.43) & 3.44 (3.50) & 176.4 (177.0) & 0.69 (0.69) \\
			
			\noalign{\smallskip}
			$^{48}$Ca + $^{238}$U & $^{50}$Ca + $^{236}$U
			& 0.2 & 1.03 & 0.55 & 0.0
			& 1.1 & 0.56 & 0.2821
			& 12.58 (12.53) & 3.27 (3.32) & 194.3 (194.9) & 0.70 (0.70) \\
			
			\noalign{\smallskip}
			$^{48}$Ti + $^{238}$U & $^{50}$Ti + $^{236}$U
			& 7.8 & 1.04 & 0.55 & 0.166
			& 1.1 & 0.56 & 0.2821
			& 12.48 (12.43) & 3.28 (3.32) & 214.7 (215.4) & 0.74 (0.75) \\
			
			\noalign{\smallskip}
			$^{48}$Ca + $^{244}$Pu & $^{50}$Ca + $^{242}$Pu
			& 0.5 & 1.03 & 0.55 & 0.0
			& 1.09 & 0.56 & 0.2917
			& 12.54 (12.49) & 3.27 (3.31) & 199.0 (199.6) & 0.71 (0.72) \\
			
			\noalign{\smallskip}
			$^{48}$Ca + $^{248}$Cm & $^{50}$Ca + $^{246}$Cm
			& 0.1 & 1.03 & 0.55 & 0.0
			& 1.09 & 0.56 & 0.2983
			& 12.56 (12.50) & 3.27 (3.31) & 202.9 (203.5) & 0.71 (0.72) \\
			
			\noalign{\smallskip}
			\hline
			\hline
		\end{tabular}
	}
	\endgroup
\end{table*}

\setlength{\tabcolsep}{6pt}
\setlength{\extrarowheight}{0pt}

A distinctive feature of the present analysis is the explicit consideration of the two-neutron ($2n$) transfer channel and its influence on the capture process. Within the EQDA framework, we assume that, because neutrons are not subject to the Coulomb repulsion, a neutron pair can be transferred at relatively large internuclear distances before the system reaches the capture barrier~\cite{Sargsyan1513,Sargsyan15,Sargsyan16}. For reactions with positive $Q_{2n}$ values, the capture process is therefore assumed to proceed through an effective post-transfer entrance channel. The post-transfer entrance channel may contain quadrupole collectivity that is not represented by the equilibrium ground-state deformation alone. Experimental studies of multinucleon-transfer reactions provide evidence for the population of low-lying collective states, including quadrupole $2^+$ states, in the transfer products~\cite{Szilner07,Montanari12}. In the present calculations, the quadrupole response of the post-transfer system is represented effectively through deformation parameters extracted from the experimental $B(E2;0^+\rightarrow2_1^+)$ values compiled in Ref.~\cite{Raman01}. These parameters are used as phenomenological measures of quadrupole collectivity in the orientation-dependent potential, rather than as equilibrium ground-state deformations or as static deformations of a specific populated state.

For the initial light projectiles, which are assumed to be in their ground states before the transfer, we adopt the equilibrium ground-state quadrupole deformations from the FRDM(2012) calculations of M\"oller et al.~\cite{Moller}: $\beta_2=-0.236$, $0$, $-0.031$, $0$, $0$, and $0.011$ for $^{30}$Si, $^{36}$S, $^{40}$Ar, $^{40}$Ca, $^{48}$Ca, and $^{48}$Ti, respectively. For the strongly deformed actinide nuclei, the quadrupole deformations are taken from the experimental $B(E2)$ evaluations of Raman et al.~\cite{Raman01}, both for the initial targets and for the corresponding post-transfer nuclei. Since these actinides are well-deformed rotational nuclei, the $B(E2)$-derived deformation provides a direct measure of their intrinsic quadrupole collectivity. The deformation parameters adopted for all effective post-transfer channels are listed in Table~\ref{tab1}.

Thus, the $2n$ transfer may substantially modify the quadrupole properties of the entrance channel. For example, in the $^{40}$Ca+$^{238}$U reaction, the initial system is characterized by $\beta_2=0$ for $^{40}$Ca and $\beta_2=0.2863$ for $^{238}$U, whereas after the transfer the effective $^{42}$Ca+$^{236}$U channel is described by $\beta_2=0.247$ and $0.2821$, respectively. Hence, in this case, the major structural change associated with the transfer occurs on the projectile side, while the strongly deformed uranium nucleus retains nearly the same quadrupole deformation.

The $2n$ transfer changes not only the deformation parameters but also the masses, radii, and other characteristics of the entrance channel; consequently, all quantities entering the calculation are recalculated for the effective system. The calculated barrier heights $V_b$, radii $R_b$, curvatures $\hbar\omega_b$ for spherical configurations, and scaling factors $\kappa$ are summarized in Table~\ref{tab1}. It is important to note, however, that for all systems considered, the values of $R_b$ and $\hbar\omega_b$ remain nearly unchanged when the $2n$ transfer is included, while $V_b$ changes only by about 0.6--0.7~MeV. Consequently, the corresponding values of $\kappa$ differ by less than 1.5\% between the calculations with and without the transfer. Test calculations with all other inputs held fixed show that such a small variation in $\kappa$ yields practically indistinguishable capture cross sections over the energy range considered here.

\begin{figure}[t!]
	\centering
	\includegraphics[scale=0.34]{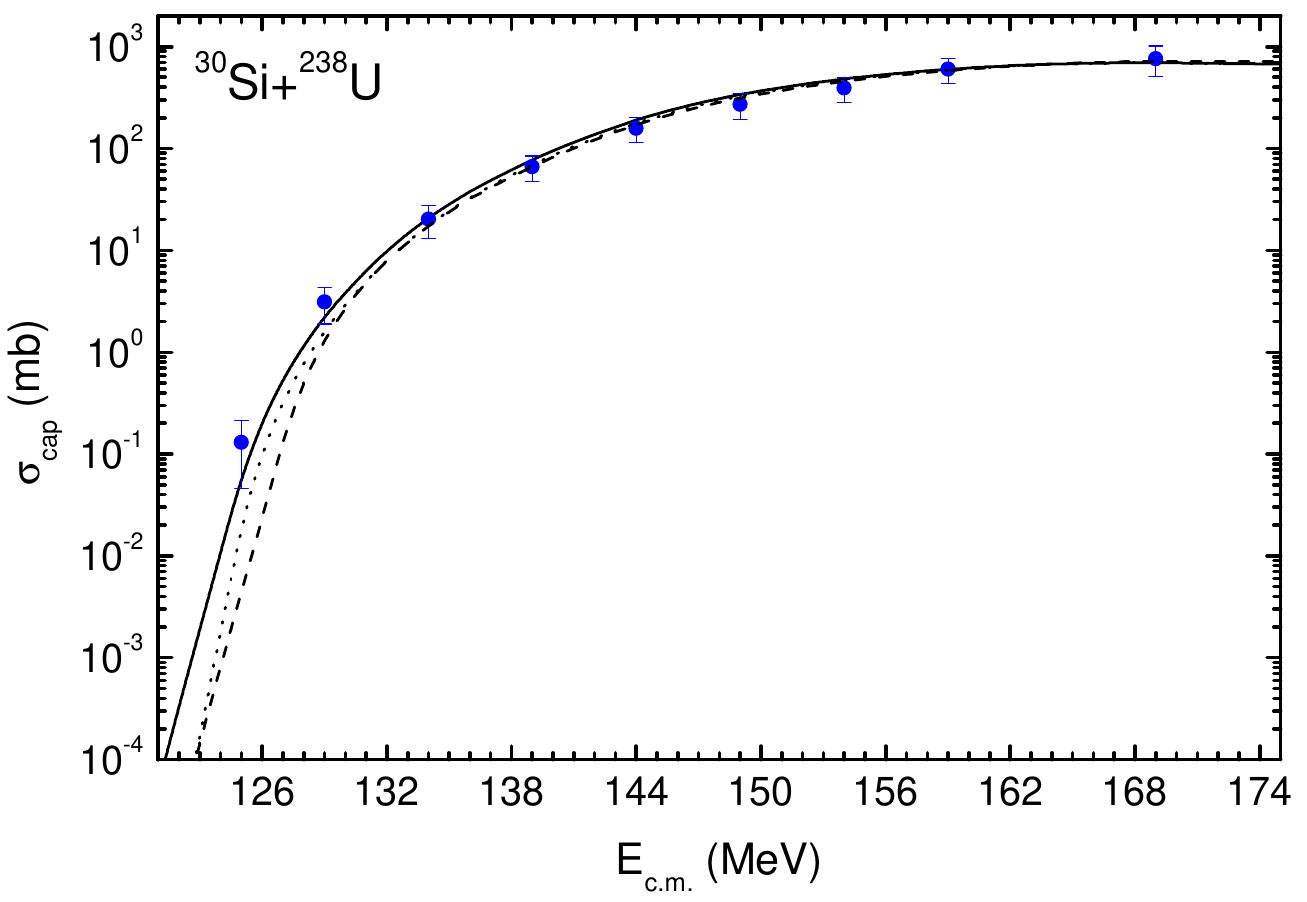}
	\caption{Comparison of calculated capture cross sections with experimental data for the $^{30}$Si + $^{238}$U reaction. The solid line represents the EQDA calculation for the effective post-transfer $^{32}$Si + $^{236}$U channel; the dashed line represents the control calculation for the initial $^{30}$Si + $^{238}$U channel without the $2n$-transfer substitution. Both calculations use coordinate-dependent friction. The dotted line corresponds to the same effective post-transfer channel but with constant friction. The experimental data are taken from Ref.~\cite{30Si238U}.}
	\label{Fig30Si238U}
\end{figure}

\begin{figure}[t!]
	\centering
	\includegraphics[scale=0.34]{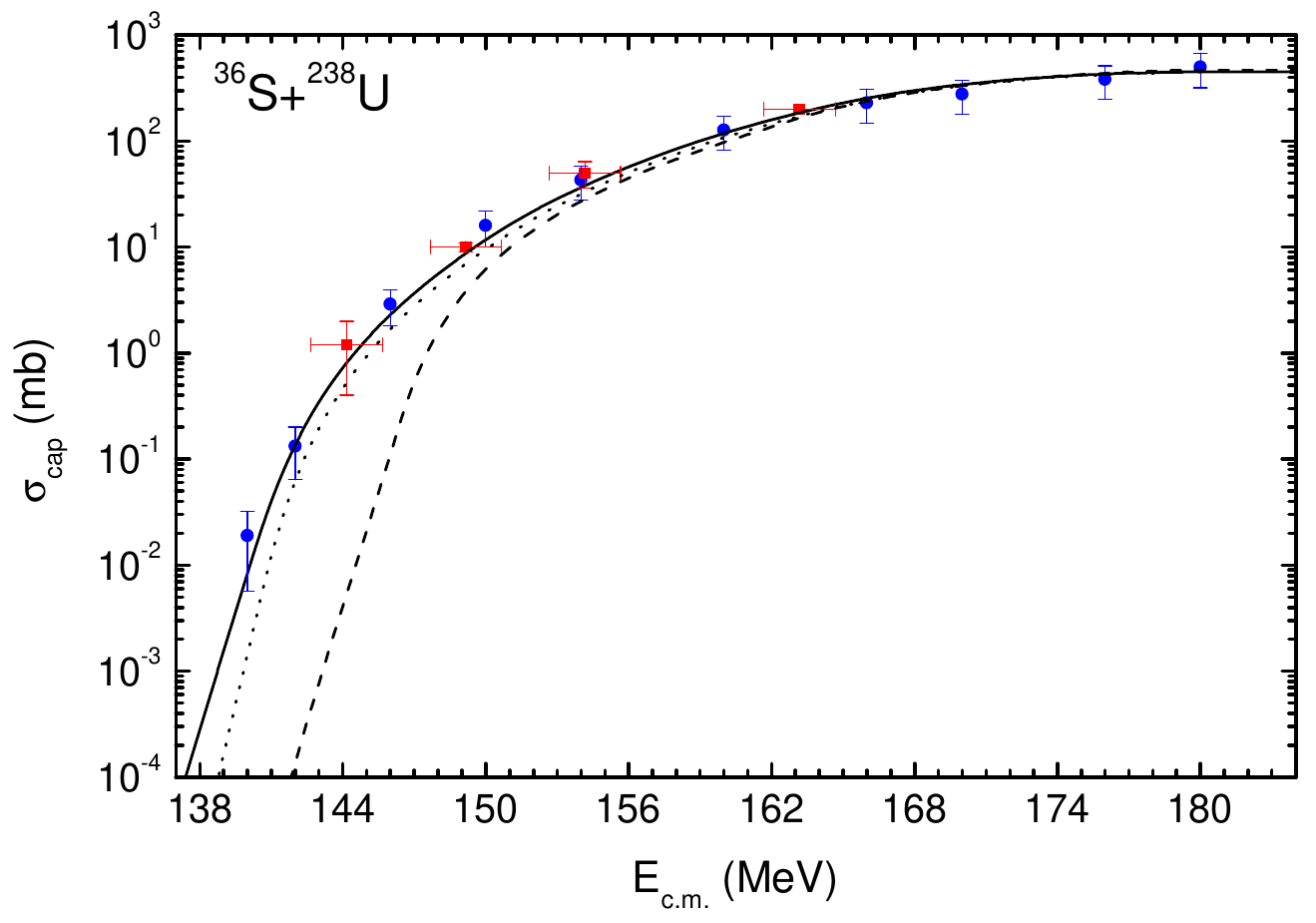}
	\caption{Same as FIG.~1, but for the $^{36}$S + $^{238}$U reaction. The experimental data are taken from Refs.~\cite{36S238U-1,36S238U-2}.}
	\label{Fig36S238U}
\end{figure}

\begin{figure}[t!]
	\centering
	\includegraphics[scale=0.34]{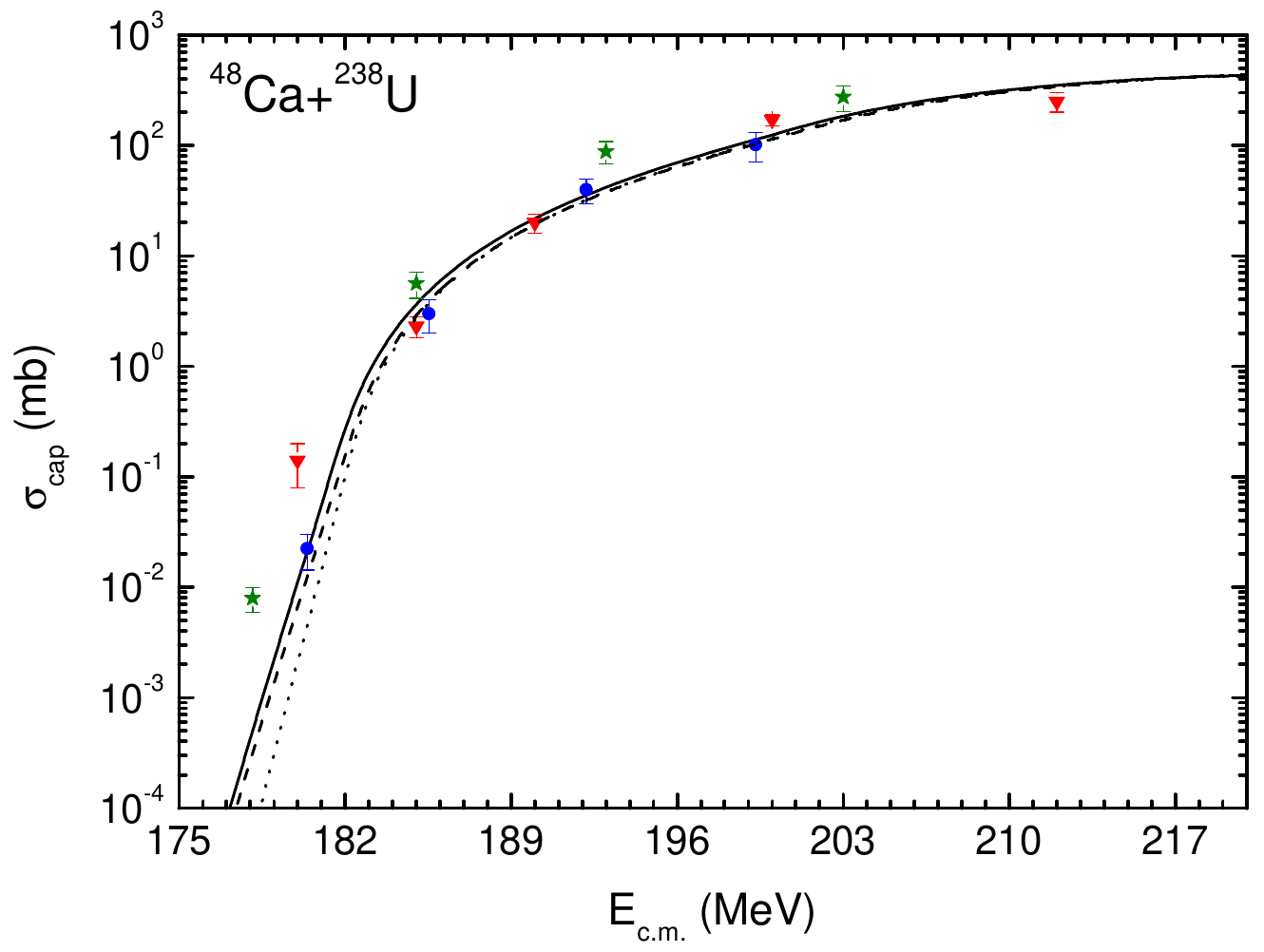}
	\caption{Same as Fig.~1, but for the $^{48}$Ca + $^{238}$U reaction. The experimental data are taken from Refs.~\cite{48Ca238U,4048Ca238U-1,48Ca238U-3}.}
	\label{Fig48Ca238U}
\end{figure}

\begin{figure}[t!]
	\centering
	\includegraphics[scale=0.34]{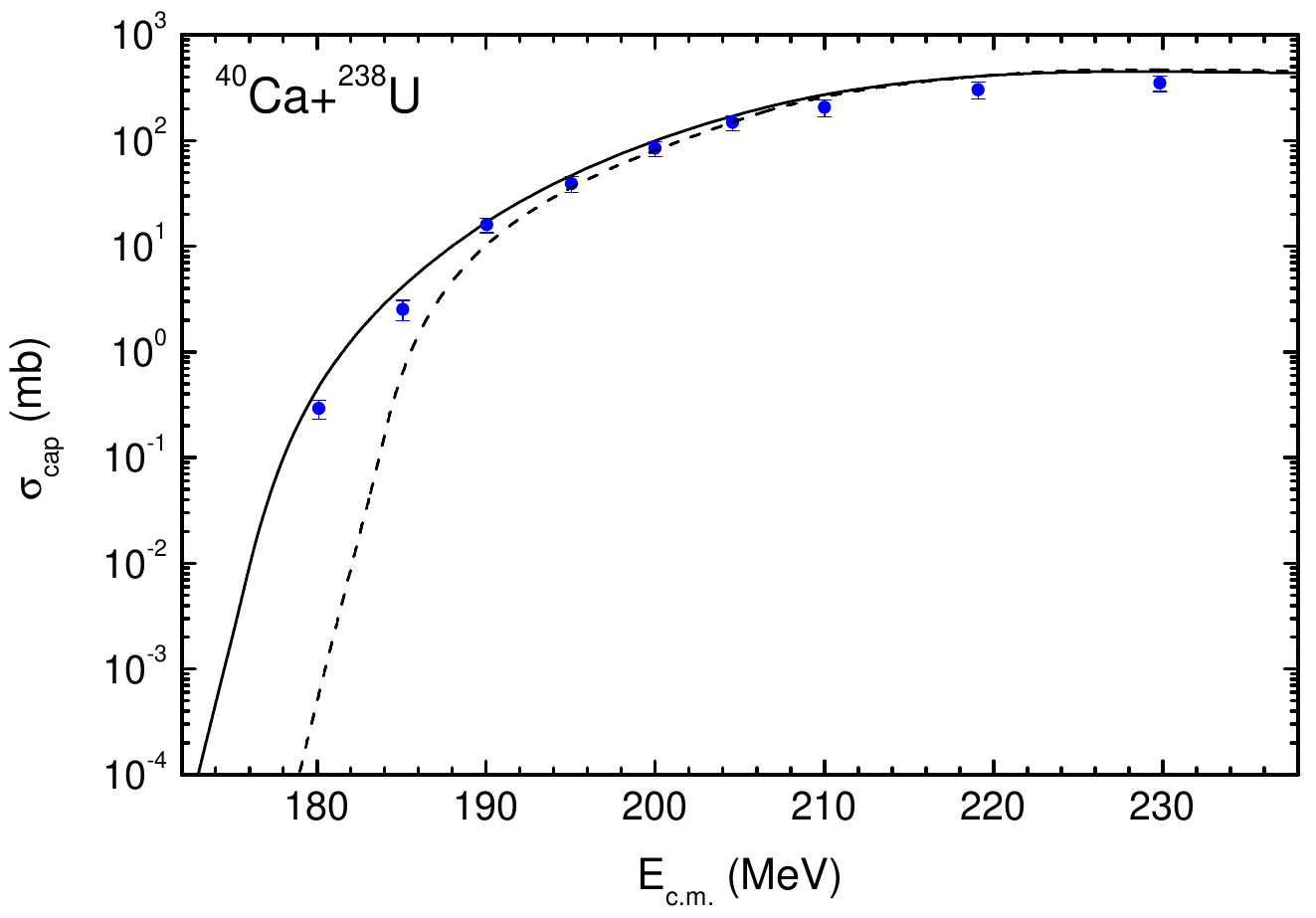}
	\caption{Comparison of the calculated capture cross sections with the experimental data for the $^{40}$Ca + $^{238}$U reaction. The solid line represents the EQDA calculation for the effective post-transfer $^{42}$Ca + $^{236}$U channel, whereas the dashed line represents the control calculation for the initial $^{40}$Ca + $^{238}$U channel without the $2n$-transfer substitution. Both calculations employ coordinate-dependent friction. The experimental data are taken from Refs.~\cite{4048Ca238U-1,4048Ca238U-2}.}
	\label{Fig40Ca238U}
\end{figure}

\begin{figure}[t!]
	\centering
	\includegraphics[scale=0.34]{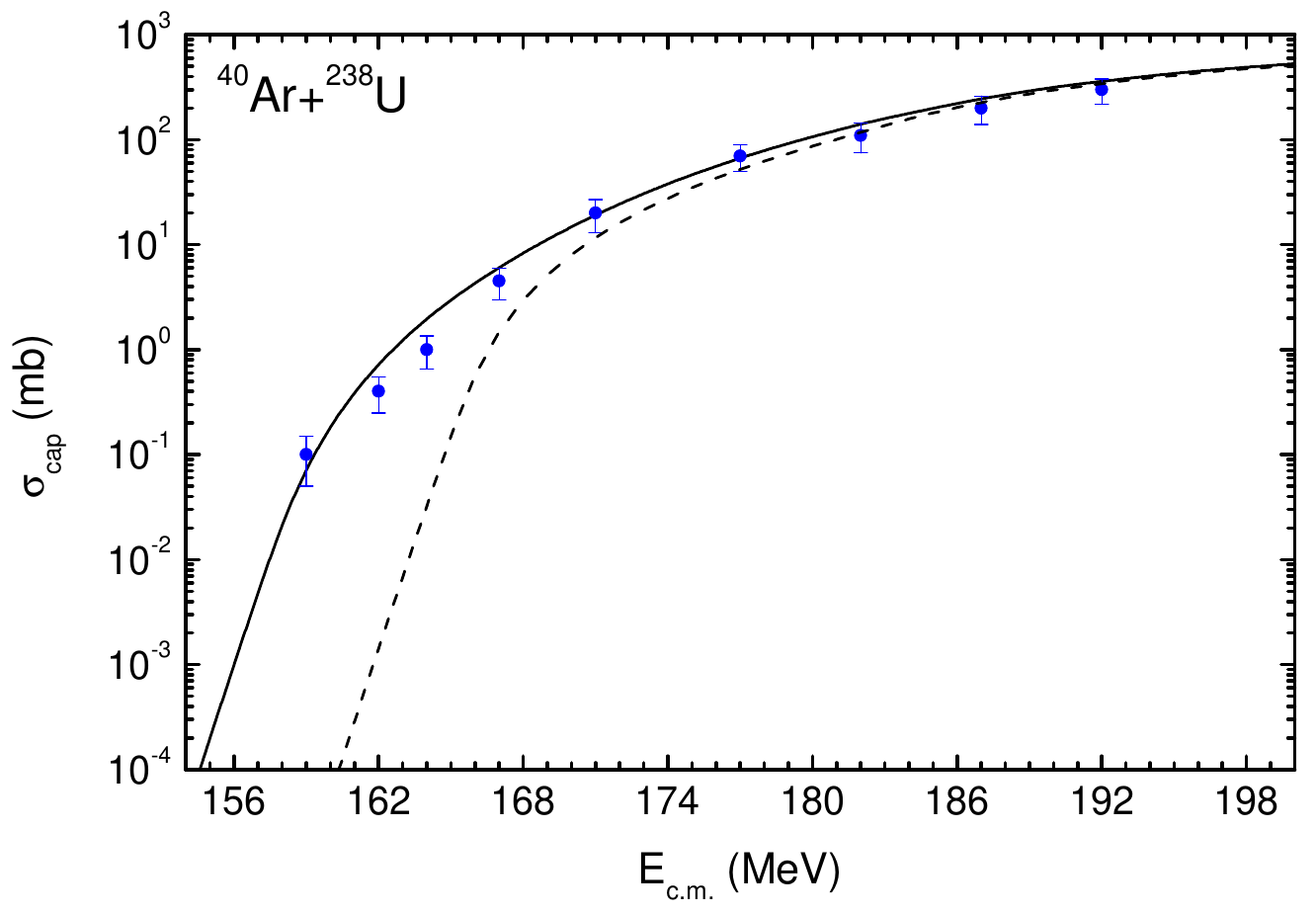}
	\caption{As in Fig.~4, but for the $^{40}$Ar + $^{238}$U reaction. The experimental data are taken from Ref.~\cite{40Ar238U}.}
	\label{Fig40Ar238U}
\end{figure}

\begin{figure}[t!]
	\centering
	\includegraphics[scale=0.34]{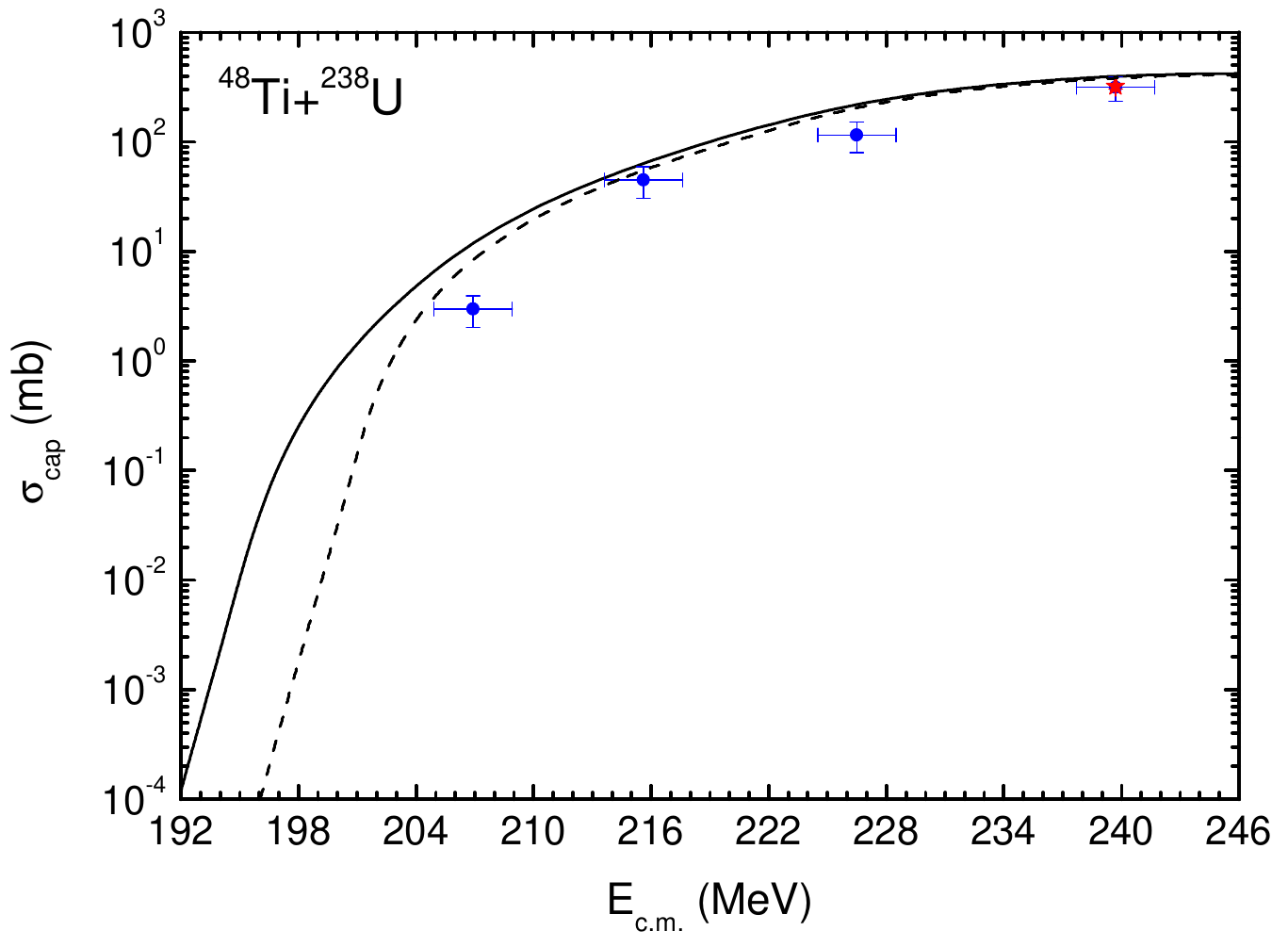}
	\caption{Same as Fig.~4, but for the $^{48}$Ti + $^{238}$U reaction. The experimental data are taken from Refs.~\cite{36S48Ca48Ti64Ni238U,16O48Ti238U}.}
	\label{Fig48Ti238U}
\end{figure}

\begin{figure}[t!]
	\centering
	\includegraphics[scale=0.34]{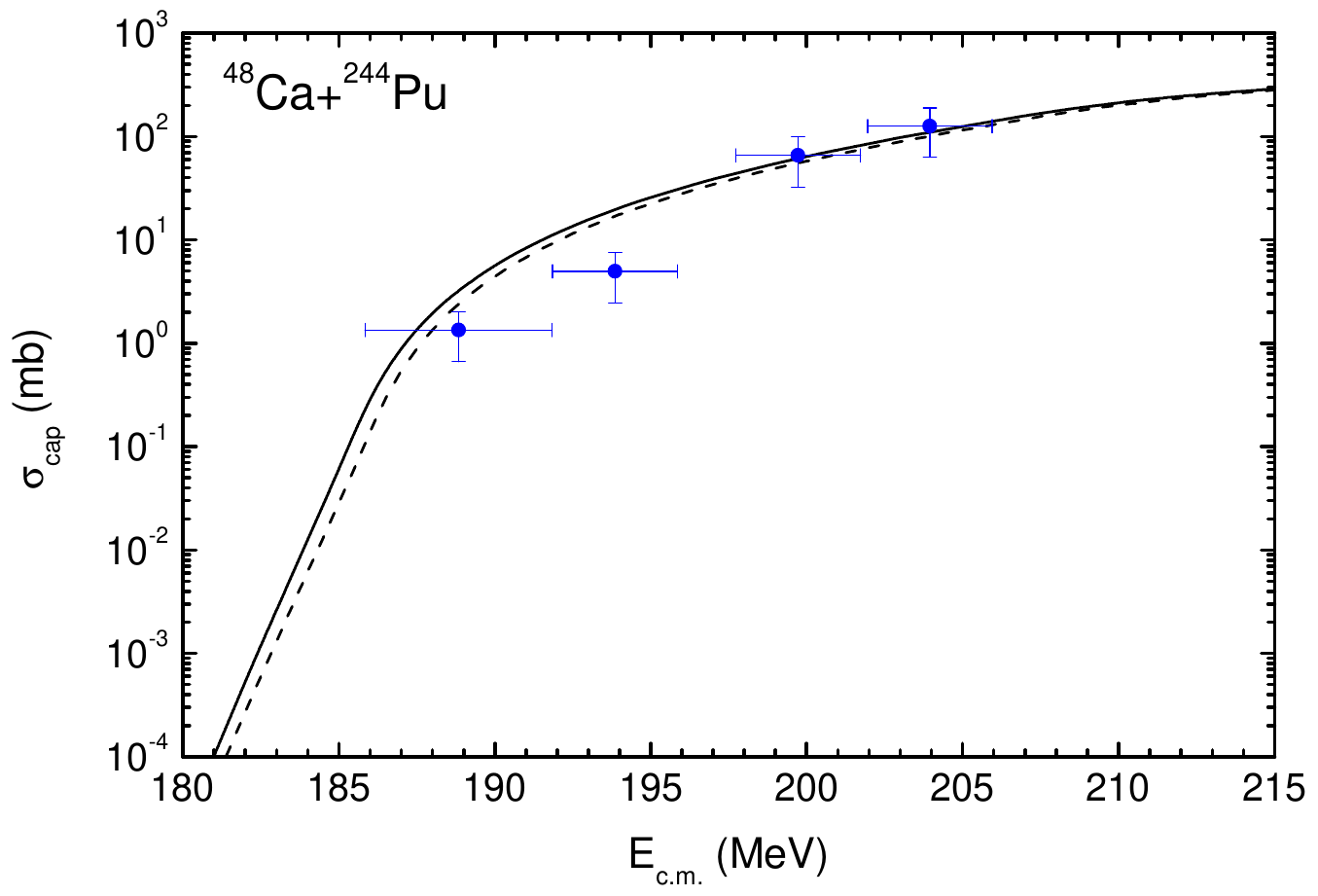}
	\caption{Same as in Fig.~4, but for the $^{48}$Ca + $^{244}$Pu reaction. The experimental data are taken from Ref.~\cite{48Ca238U244Pu248Cm}.}
	\label{Fig48Ca244Pu}
\end{figure}

\begin{figure}[t!]
	\centering
	\includegraphics[scale=0.34]{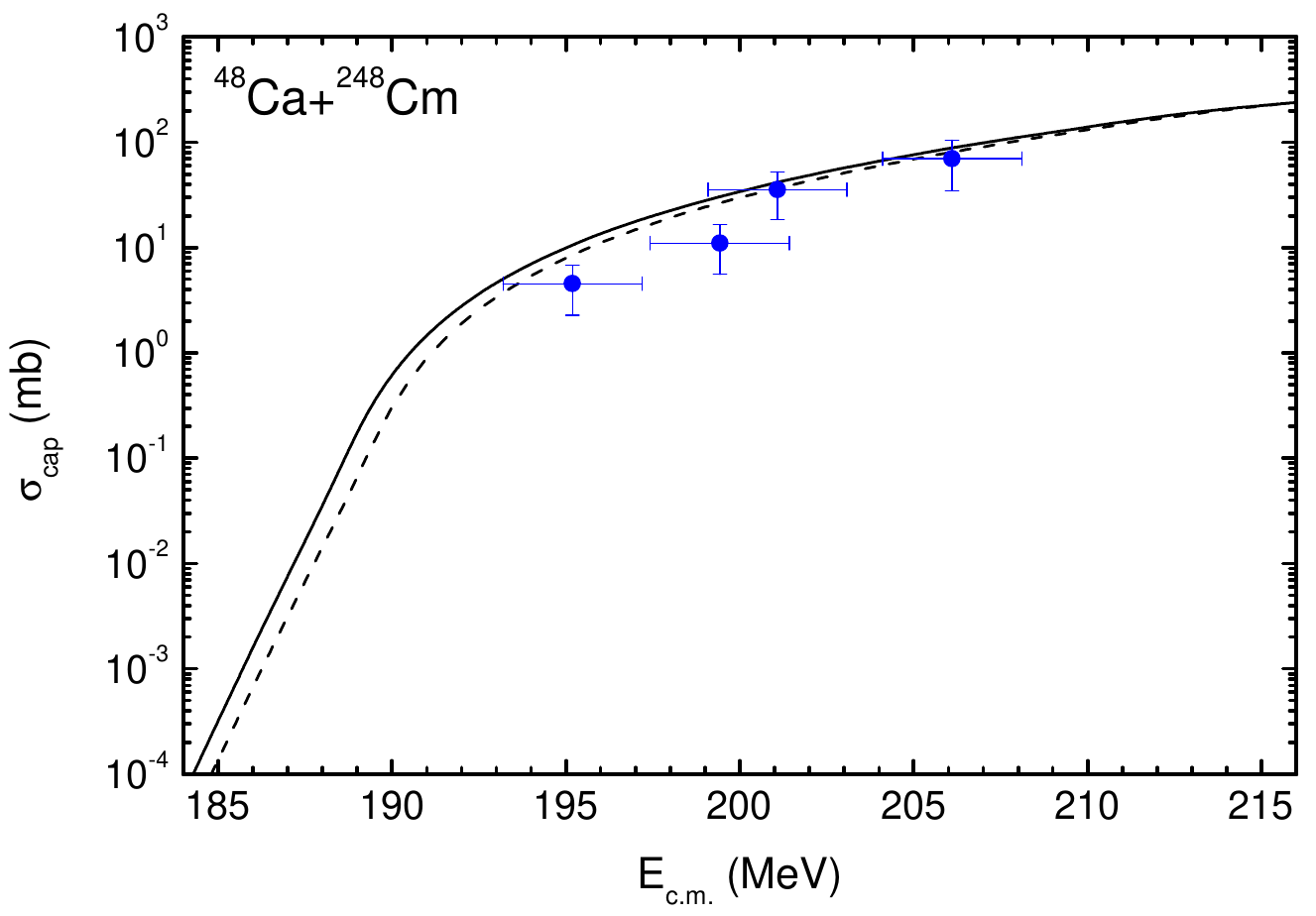}
	\caption{Same as Fig.~4, but for the $^{48}$Ca + $^{248}$Cm reaction. The experimental data are taken from Ref.~\cite{48Ca238U244Pu248Cm}.}
	\label{Fig48Ca248Cm}
\end{figure}

\begin{figure}[t!]
	\centering
	\includegraphics[scale=0.71]{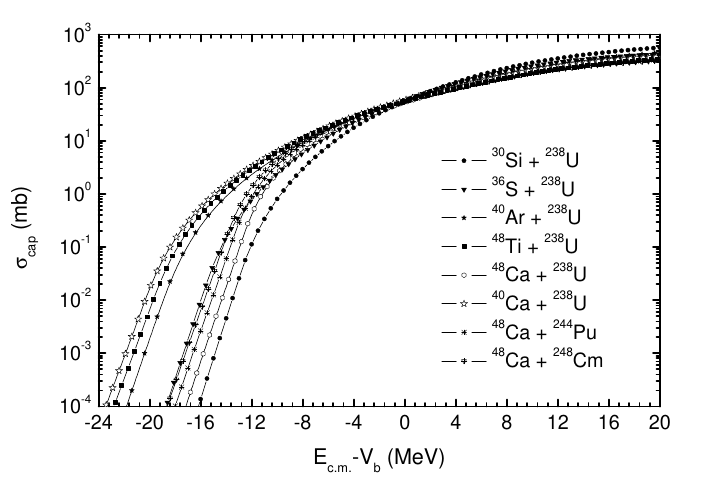}
	\caption{The calculated capture cross sections exhibit a systematic dependence on the energy relative to the spherical Coulomb barrier $V_b$ for all reaction systems studied in this work. The different line-symbol combinations represent the EQDA calculations for the projectile-target pairs indicated in the legend.}
	\label{All}
\end{figure}

The calculated capture cross sections for various projectile-target combinations involving actinide nuclei are presented in Figs.~1--8. Overall, the EQDA provides a consistent description of the experimental data across all considered reaction systems, including the deep sub-barrier region. For instance, for the $^{30}$Si+$^{238}$U reaction (Fig.~1), the calculation reproduces the experimental data down to energies approximately 10~MeV below the spherical Coulomb barrier $V_b$. A similar agreement is obtained for the $^{36}$S+$^{238}$U (Fig.~2) and $^{48}$Ca+$^{238}$U (Fig.~3) systems, where the calculations follow the experimental trend down to nearly 15~MeV below the barrier.
For the $^{48}$Ca+$^{238}$U reaction (Fig.~3), the available experimental data from different groups exhibit noticeable discrepancies and indicate different trends in the sub-barrier region. The figure shows that our calculation is in good agreement with the experimental data obtained by Nishio et al.~\cite{4048Ca238U-1} (blue circles) and reproduces the observed slope of the excitation function.
For heavier systems, such as $^{48}$Ti+$^{238}$U (Fig.~6) and those involving $^{244}$Pu and $^{248}$Cm targets (Figs.~7 and 8), the experimental situation is more challenging. For these reactions, high-precision data at energies significantly below the Coulomb barrier are scarce. Moreover, the relatively large experimental uncertainties in the determination of the center-of-mass energy often obscure the detailed energy dependence of the capture excitation function in the sub-barrier region.

As can be seen from Figs.~1--8, the difference between the initial- and effective-channel calculations is most pronounced in those reaction systems where the adopted quadrupole deformation changes substantially. Because the initial projectiles are described by FRDM(2012) equilibrium deformations, while the effective post-transfer projectiles use $B(E2)$-derived values, the separation between the solid and dashed curves reflects both the channel substitution and the change in the deformation prescription. Because the deformation-dependent part of the Coulomb interaction increases with the charge product $Z_1Z_2$, the influence of such structural changes becomes stronger for heavier projectile-target combinations. Accordingly, among the systems considered here, the largest differences between the initial- and effective-channel calculations are observed for the $^{40}$Ca+$^{238}$U and $^{40}$Ar+$^{238}$U reactions. For the systems showing the largest differences between the two calculations, the results suggest that the dominant contribution is associated with the modification of the nuclear deformation. In particular, the modification of the quadrupole deformation changes the orientation dependence of the Coulomb barrier and thereby affects both the magnitude and the curvature of the sub-barrier excitation function.

To examine the role of coordinate-dependent friction, calculations with constant values $\hbar\lambda=2$~MeV and $\hbar\gamma=32$~MeV are also shown in Figs.~1--3 as dotted lines. Near and slightly below the Coulomb barrier, the two prescriptions give very similar capture cross sections, whereas the difference increases toward lower energies. At the lowest measured energies, the constant-friction calculation yields cross sections that are smaller by approximately a factor of 5 for $^{30}$Si+$^{238}$U and by approximately a factor of 8 for $^{36}$S+$^{238}$U, while the effect is noticeably weaker for $^{48}$Ca+$^{238}$U. This behavior reflects the fact that, as the external turning point moves outward, the nuclear interaction and hence the friction decrease, whereas the constant-friction approximation retains the stronger barrier-region dissipation. The quantitative magnitude of this effect is system dependent, as indicated by the weaker separation observed for the $^{48}$Ca+$^{238}$U reaction.

In addition to the structural changes induced by neutron transfer, the entrance-channel dynamics is another important factor determining the behavior of the capture excitation function. In the EQDA, one of the quantities characterizing this dynamics is the scaling factor $\kappa$. As demonstrated in our previous studies for lighter and medium-mass systems \cite{Sargsyan20,Sargsyan22}, the scaling factor $\kappa$ influences the slope of the sub-barrier excitation function: smaller calculated values of $\kappa$ are generally associated with a steeper decrease of the capture cross section. For the heavy systems investigated in the present work, the calculated values of $\kappa$ range from $\kappa=0.63$ for the $^{30}$Si+$^{238}$U reaction to $\kappa=0.74$ for the $^{48}$Ti+$^{238}$U reaction (see Table~\ref{tab1}).

The systematic representation in Fig.~9 illustrates the interplay between structural and dynamical effects in the sub-barrier capture process. To facilitate comparison among different reaction systems, the excitation functions are shown as functions of $E_{\text{c.m.}}-V_b$, thereby removing the leading difference associated with the spherical Coulomb-barrier heights. Moreover, for all six reactions with the $^{238}$U target, the $2n$ transfer leads to the same effective target nucleus, $^{236}$U, with the same adopted quadrupole deformation $\beta_2=0.2821$.
Therefore, within this subset, the differences between the excitation functions may reflect the combined influence of projectile deformation, the charge-dependent contribution of target deformation, and the entrance-channel dynamics characterized in part by $\kappa$.
These contributions, however, cannot be disentangled from the systematics shown in Fig.~9 alone.

The $^{40}$Ca+$^{238}$U, $^{40}$Ar+$^{238}$U, and $^{48}$Ti+$^{238}$U reactions exhibit a relatively slow decrease in the capture cross section at sub-barrier energies. Their effective projectile deformation parameters are $\beta_2^{(1)}=0.247$, $0.275$, and $0.166$, while the corresponding scaling factors are $\kappa=0.72$, $0.69$, and $0.74$, respectively. In contrast, the $^{30}$Si+$^{238}$U and $^{36}$S+$^{238}$U reactions show a considerably steeper fall-off, although their effective projectile deformations, $\beta_2^{(1)}=0.217$ and $0.246$, are comparable to those of the former reactions. At the same time, these two reactions have the smallest calculated scaling factors, $\kappa=0.63$ and $0.66$. The $^{48}$Ca-induced reactions represent a complementary case, since the projectile remains essentially spherical after the transfer.

These comparisons show that the projectile deformation alone does not determine the behavior of the sub-barrier excitation function. The quadrupole collectivity modifies the orientation dependence of the interaction and effectively lowers the Coulomb barrier for favorable configurations, while the calculated value of $\kappa$ influences the energy dependence of the dynamical quantities entering the EQDA capture probability.
In particular, the steep fall-off of the $^{30}$Si- and $^{36}$S-induced excitation functions, despite their sizable effective quadrupole deformations, may be associated in part with their smaller values of $\kappa$.

\section{SUMMARY}

In the present work, we performed a systematic study of the capture cross sections for various projectile-target combinations involving the actinide nuclei ($^{238}$U, $^{244}$Pu, and $^{248}$Cm) using the Extended Quantum Diffusion Approach (EQDA). This approach, which accounts for coordinate-dependent friction, provides a consistent description of the experimental data down to deep sub-barrier energies, reaching about 15~MeV below the Coulomb barrier in some reactions. For reactions with positive $Q_{2n}$ values, the assumed transfer is modeled by an effective post-transfer entrance channel with modified nuclear properties, including the change from FRDM(2012) equilibrium projectile deformations to $B(E2)$-derived effective deformations.

A comparison with constant-friction calculations shows that the coordinate dependence of friction has only a minor effect near the Coulomb barrier but becomes increasingly important toward deep sub-barrier energies. At the lowest measured energies, the difference reaches a factor of approximately 5 for the $^{30}$Si+$^{238}$U reaction and a factor of 8 for $^{36}$S+$^{238}$U.

A systematic analysis of the results shows that the behavior of the capture excitation functions is governed by an interplay between the nuclear deformation of the effective entrance channel and the entrance-channel dynamics. Quadrupole deformation modifies the orientation dependence of the Coulomb barrier and can enhance the sub-barrier capture probability for favorable orientations. At the same time, the calculated scaling factor $\kappa$ influences the energy dependence of the dynamical quantities entering the EQDA capture probability. In particular, for the $^{30}$Si- and $^{36}$S-induced reactions, the steeper fall-off of the excitation functions, despite their sizable effective quadrupole deformations, may be partly associated with their smaller values of $\kappa$. These results demonstrate that both structural and dynamical effects must be taken into account for a consistent description of deep sub-barrier capture in actinide-based reactions.

Since the main dynamical quantities are determined independently rather than adjusted to individual sub-barrier excitation functions, the present approach can also provide predictive estimates of capture cross sections for reactions relevant to future superheavy-element synthesis experiments.


\newpage
\begin{thebibliography}{99}

\bibitem{Stokstad78}	R.G. Stokstad {\it et al.}, Phys. Rev. Lett. \textbf{41}, 465 (1978).
\bibitem{Reisdorf82}	W. Reisdorf {\it et al.},  Phys. Rev. Lett. \textbf{49}, 1811 (1982).	
\bibitem{Montagnoli23}	G. Montagnoli, A. Stefanini, Eur. Phys. J. A  {\bf 59}, 138 (2023).
\bibitem{Jiang24}		C. L. Jiang {\it et al.}, Phys. Rev. Lett. {\bf 93}, 012701 (2004).
\bibitem{Stefanini10}	A. M. Stefanini {\it et al.}, Phys. Rev. C {\bf 82}, 014614 (2010).
\bibitem{Jiang06}		C. L. Jiang {\it et al.}, Phys. Lett. B {\bf 640}, 18 (2006).

\bibitem{Sargsyan09} 	V. V. Sargsyan, Z. Kanokov, G. G. Adamian, N. V. Antonenko, W. Scheid, Phys. Rev. C \textbf{80}, 034606 (2009); Phys. Rev. C \textbf{80}, 047603 (2009).
\bibitem{Sargsyan10}	V. V. Sargsyan, G. G. Adamian, N. V. Antonenko, W. Scheid, Eur. Phys. J. A \textbf{45}, 125 (2010).
\bibitem{Sargsyan11} 	V. V. Sargsyan, G. G. Adamian, N. V. Antonenko, W. Scheid, H. Q. Zhang, Eur. Phys. J. A \textbf{47}, 38 (2011).
\bibitem{Sargsyan1112} 	V. V. Sargsyan, G. G. Adamian, N. V. Antonenko, W. Scheid, H. Q. Zhang, Phys. Rev. C \textbf{84}, 064614 (2011); Phys. Rev. C \textbf{85}, 024616 (2012); Phys. Rev. C \textbf{85}, 069903 (2012).
\bibitem{Sargsyan16} 	V. V. Sargsyan, Z. Kanokov, G. G. Adamian, N. V. Antonenko, Phys. Part. Nucl. \textbf{47}, 157 (2016).	

\bibitem{Sargsyan20}	V. V. Sargsyan, G. G. Adamian, N. V. Antonenko, H. Lenske, Eur. Phys. J. A \textbf{56}, 19 (2020).
\bibitem{Sargsyan22}	V. V. Sargsyan, G. G. Adamian, N. V. Antonenko, H. Lenske, Phys. Lett. B \textbf{824}, 136792 (2022).
\bibitem{Dodonov86}		V. V. Dodonov, V. I. Man’ko, Trudy Fiz. Inst. AN \textbf{167}, 7 (1986).
\bibitem{Adamian05}		G. G. Adamian, N. V. Antonenko, Z. Kanokov, V. V. Sargsyan, Theor. Math. Phys. \textbf{145}, 1443 (2006).
\bibitem{Kanokov05}		Z. Kanokov, Y. V. Palchikov, G. G. Adamian, N. V. Antonenko, W. Scheid, Phys. Rev. E \textbf{71}, 016121 (2005); \textbf{71}, 016122 (2005).
\bibitem{Gross78}		D. H. E. Gross, H. Kalinowski, Phys. Rep. \textbf{45}, 175 (1978).
\bibitem{Weidemul80}	H. A. Weidenmüller, Progr. Part. Nucl. Phys. \textbf{3}, 49 (1980).
\bibitem{Sargsyan24}	V. V. Sargsyan, G. G. Adamian, N. V. Antonenko, Eur. Phys. J. A \textbf{60}, 180 (2024).
\bibitem{Denisov07}		V. Yu. Denisov, N. A. Pilipenko, Phys. Rev. C \textbf{76}, 014602 (2007).
\bibitem{Migdal67} 		A. B. Migdal, \textit{Theory of Finite Fermi Systems and Applications to Atomic Nuclei} (Wiley, New York, 1967).
\bibitem{Sargsyan1513}   		V. V. Sargsyan, G. G. Adamian, N. V. Antonenko, W. Scheid,  H. Q. Zhang, Phys. Rev. C {\bf 91}, 014613 (2015);
Eur. Phys. J. A  \textbf{49}, 54 (2013).
\bibitem{Sargsyan15}  			G. Scamps, V. V. Sargsyan, G. G. Adamian, N. V. Antonenko,  D. Lacroix, Phys. Rev. C {\bf 91}, 024601 (2015).

\bibitem{Szilner07} 	S. Szilner {\it et al.}, Phys. Rev. C \textbf{76}, 024604 (2007).
\bibitem{Montanari12}	D. Montanari {\it et al.}, Phys. Rev. C \textbf{85}, 044301 (2012).

\bibitem{Raman01}		S. Raman, C. W. Nestor, JR.,  P. Tikkanen, Atomic Data and Nuclear Data Tables \textbf{78}, 1 (2001).
\bibitem{Moller}		P. M{\"o}ller, A. J. Sierk, T. Ichikawa, H. Sagawa, Atomic Data and Nuclear Data Tables \textbf{109-110}, 1 (2016).

\bibitem{30Si238U}      K. Nishio {\it et al.}, Phys. Rev. C {\bf 82}, 044604 (2010).
\bibitem{36S238U-1}             K. Nishio {\it et al.}, Phys. Rev. C {\bf 77}, 064607 (2008).
\bibitem{36S238U-2}             M. G. Itkis {\it et al.}, Nucl. Phys. A {\bf 834}, 374c (2010).
\bibitem{48Ca238U}              M. G. Itkis {\it et al.}, Nucl. Phys. A {\bf 734}, 136 (2004).
\bibitem{4048Ca238U-1}          K. Nishio {\it et al.}, Phys. Rev. C {\bf 86}, 034608 (2012).
\bibitem{48Ca238U-3}            E. M. Kozulin {\it et al.}, Phys. Lett. B {\bf 686}, 227 (2010).
\bibitem{4048Ca238U-2}          W. Q. Shen {\it et al.}, Phys. Rev. C {\bf 36}, 115 (1987).
\bibitem{40Ar238U}              K. Nishio, J. Phys. Conf. Ser. \textbf{282}, 012011 (2011).
\bibitem{36S48Ca48Ti64Ni238U}   E. M. Kozulin {\it et al.}, Phys. Rev. C {\bf 94}, 054613 (2016).
\bibitem{16O48Ti238U}           J. Toke {\it et al.}, Nucl. Phys. A {\bf 440}, 327 (1985).
\bibitem{48Ca238U244Pu248Cm}    E. M. Kozulin {\it et al.}, Phys. Rev. C {\bf 90}, 054608 (2014).




\end{thebibliography}
\end{document}